\documentclass[11pt]{article}

\usepackage[a4paper,margin=1in]{geometry}

\usepackage{amsmath}
\usepackage{amssymb}
\usepackage{bm}
\usepackage{cite}
\usepackage[hidelinks]{hyperref}

\numberwithin{equation}{section}

\usepackage{titlesec}
\usepackage{graphicx}

\title{Mode Mixing Method for Multimode Interferometer: Noise Spikes, Inverse Design of Reflection Echo Suppression}
\author{Denis Karpov, Quix Quantum B.V., Netherlands}

\begin{document}
\maketitle

\begin{abstract}
Despite their compact footprint, fabrication tolerance and high splitting balance multimode interferometers suffer from internal reflection echoes that can limit their use in quantum photonic circuits. The proposed approach uses mode mixing method to calculate echo dwelling time and to suppress echo. Rather than eliminating reflection itself, the reflected field is transformed into a modal superposition that is approximately orthogonal to the port state. An analytical solution is derived for linearly tilted reflecting facets. Dwelling time for echo modes allows to design time-bin protocol for single photons to exclude detector blinding. Cavity mode-mixing formalism provides a substantial computational speedup over FDTD simulations exceeding \(10^{6}\)  in resolving echo resonances, enabling large-scale inverse design and efficient optimization of echo amplitude and dwelling time. Using inverse design based on mode mixing, we obtain a robust MMI geometry with a predicted nominal echo suppression exceeding \(100\,\mathrm{dB}\). We analyze the design’s robustness to fabrication errors in the facet tilt angle. Full 3D FDTD simulations demonstrate agreement with the analytical solution.

\end{abstract}

\maketitle

\section{Introduction}

Multimode-interference (MMI) devices are widely used as compact optical
splitters, combiners, and couplers in photonic integrated circuits \cite{Soldano1995,Bachmann1994}. Although conventional MMI theory is primarily formulated for forward
propagation, the same multimode interference mechanism also governs the
behavior of reflected fields. Pennings \textit{et al.} demonstrated that
reflections in an MMI cannot in general be understood solely in terms of
a scalar interface reflectivity: the self-imaging process can reconstruct
reflected fields at particular access waveguides and can support internal
resonant field configurations \cite{Pennings1994}. Experimental
reflectometry subsequently confirmed the relevance of parasitic
reflections in passive MMI couplers \cite{Erasme1997}. Such reflections
are particularly undesirable in circuits containing resonant elements,
optical amplifiers, narrow-linewidth sources, or other components
sensitive to coherent optical feedback.

Using MMI in quantum PIC limited by it is strong internal reflection echos which can be injected from pump network to single photons network \cite{Mahmudlu2023, Faruque2018}. Pump noise significantly reduce performance of photonic gate by reducing HOM visibility \cite{Ollivier2021} and fidelity of quantum algorithm \cite{Green2013}. The main concern is roundtrip echo to input and output channels which can be false time-bin excitation, undesireble excitations and blinding of single photon detectors. But at the same time MMI quite promissing component, which provide uncomparable high robustness, small footprint, versatile design. 

Several geometrical approaches have consequently been proposed to reduce
MMI back-reflection. Modified termination geometries and optimized MMI
layouts have demonstrated experimentally substantial reflection reduction \cite{Gottesman2000,Hanfoug2006}. These results indicate that the shape of
the reflecting boundary provides an additional degree of freedom for
reflection engineering.

Spectral refractometer analysis \cite{Hanfoug2006, Kleijn2014} via spectral spikes is a useful approach for experimental evidence but does not bring proper cost function for design optimization. Other authors demonstrate field pattern declaring echo reduction cause absence of field intensity at reflection surfaces and mode in output waveguide via time domain FDTD simulations. There is also approach to send reflection to slab dump using "butterfly" geometry \cite{Kleijn2014, MillanMejia2017}.  All this approaches kind of numerical phenomenology which is computationally expensive and does not provide any physical formalism, design rules and cost function for optimization loop without heavy computations.

We present mode mixing method (MMM)\cite{Karpov2022, Gulati2017} adapted for echo in MMI. We derive analytical solution in spirit of classical work of L.~B. Soldano and E.~C.~M. Pennings \cite{Soldano1995}. Proposed formalism is not limited only theoretical analyses and starting point for FDTD fine tuning calculations but also can be used as range and cost functions for inverse design approaches such as the evolution algorithm \cite{Karpov2022NJP} and the inverse design based on convolution neural networks for mode on-demand methods \cite{Karpov2023}. Robust inverse design requires millions of simulations, making FDTD computationally expensive. At the same time, FDTD struggles to resolve resonances due to embedded propagation times, making it impractical for studying echo resonances—especially in an inverse-design workflow. Furthermore, unlike telecom applications, single-photon applications require optimizing the arrival time of the echo photon rather than its amplitude level. To address both challenges, a mode-mixing formalism for cavities is well suited.

\section{Echo in Mixed Mode Basis}

The transverse field distribution of the $j$th resonant eigenmode
of the MMI cavity can be expressed as a linear superposition of
the guided modes of the multimode section,
\begin{equation}
    \Psi_j(x,z) = \sum_{m=1} C_{jm}\,\psi_m(x)e^{i\beta_mz},
    \label{eq:resonant_eigenmodes}
\end{equation}
where $\psi_m(x,z)$ denotes the transverse field profile of the
$m$th guided mode, and $C_{jm}$ are the expansion coefficients.

\begin{equation}
\psi_n(x)
=
\sqrt{\frac{2}{W}}
\sin
\left[
k_n
\left(
x+\frac{W_{}}{2}
\right)
\right],
\qquad
k_n=\frac{n\pi}{W}
\end{equation}

where $n=1,2,\ldots$. The corresponding longitudinal propagation constants
are

\begin{equation}
\beta_n
=
\sqrt{
k_0^2 n_r^2-k_n^2}
\approx
k_0 n_r
-
\frac{n^2\pi\lambda_0}
{4n_r W^2}.
\end{equation}

Here $n_r$ and $k_0$ are the refractive index of the MMI coupler and the free space wavevector, respectively.

Let the material boundary of the MMI be located at  profile

\begin{equation}
z=L+f(x).
\end{equation}

At the reflecting interface, the incident MMI modes are coherently mixed. If $r(x)$ denotes the local complex reflection coefficient on the MMI facet interface, the reflection counter propagating coupling matrix is

\begin{equation}
R_{mn}
=
\int_{S}
r(x)\,\phi_m^*(x)\phi_n(x)
\exp[-i(\beta_m+\beta_n)f(x)]
\,dx.
\label{eq:Rmn_general}
\end{equation}

\begin{figure}[t]

    \includegraphics[width=0.90\columnwidth]{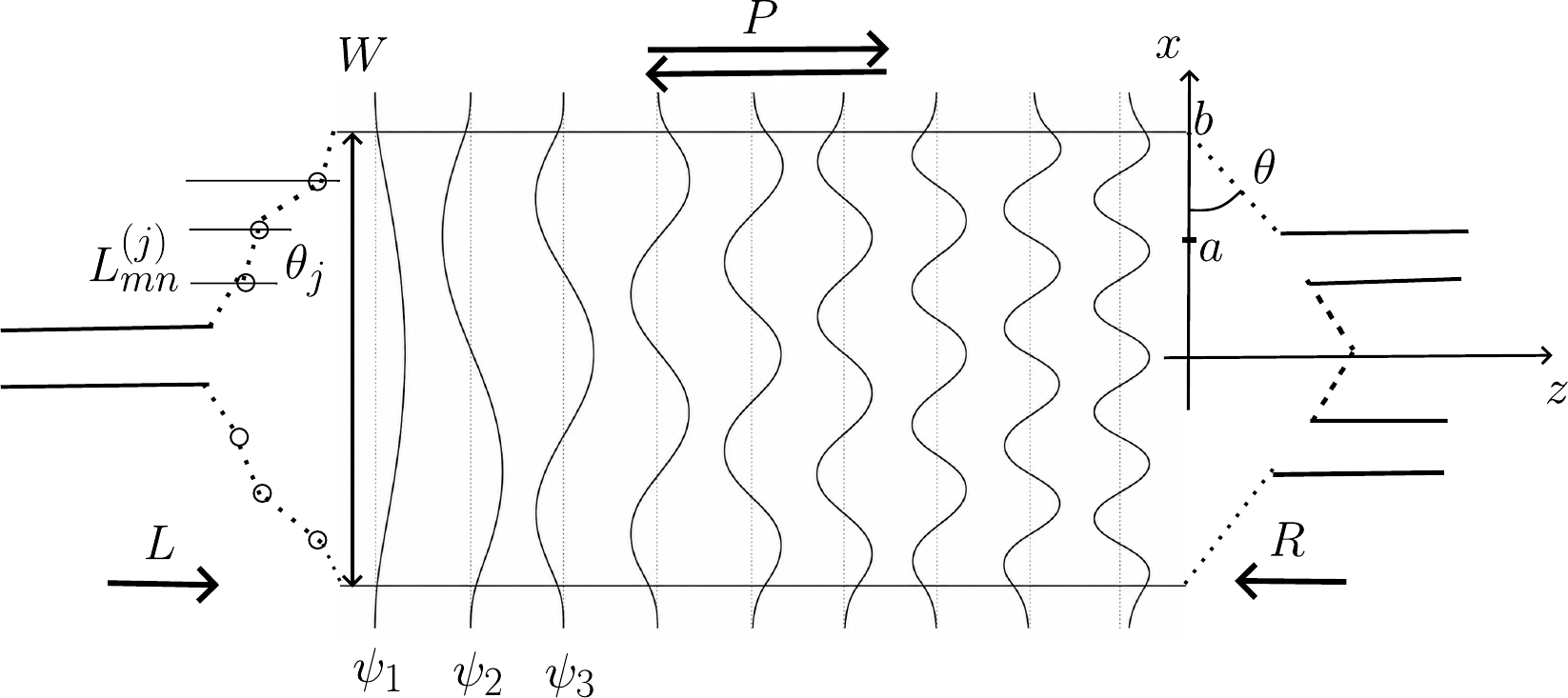}

    \caption{Schematic of an MMI. Dashed lines corresponds to reflecting surfaces. Propagation and reflection regions are schematically designated by $P$ and $R$ matrices. MMI represented without input/output waveguide tapers for simplicity.}
    \label{fig:mmi}
\end{figure}

Expression~\eqref{eq:Rmn_general} is the guided-wave analogue of a shaped reflecting surface in plane wave approximation, see Figure \ref{fig:mmi}. Propagation of the MMI modes over the distance \(L\) is described by matrix:

\[
P
=
\operatorname{diag}
\left(
e^{i\beta_1L},
e^{i\beta_2L},
\ldots
\right).
\]

then round-trip operator

\[
M
=
LPRP.
\]
where by $L$ and $R$ we designate reflections on left and right walls respectively. In mixed biorthogonal basis, the eigenvectors of any round-trip operator $M$ are

\begin{equation}
\begin{aligned}
    M\Psi_j(x,z)
    &=\mu_j\Psi_j(x,z)
\end{aligned}
\end{equation}

The eigenvalue \(\mu_q\) determines the complex amplitude accumulated by this field during one complete round trip. It measures how well mode reproduces itself after one round trip. Each eigenmode is characterized by its round-trip power loss $\mathcal{L}_j$ and
accumulated phase $\phi_j$ such as
\begin{equation}
    \mathcal{L}_j = 1-|\mu_j|^2,
    \qquad
    \phi_j = \arg(\mu_j),
    \label{eq:eigenmode_characteristics}
\end{equation}

\begin{figure}[t]

    \includegraphics[width=0.90\columnwidth]{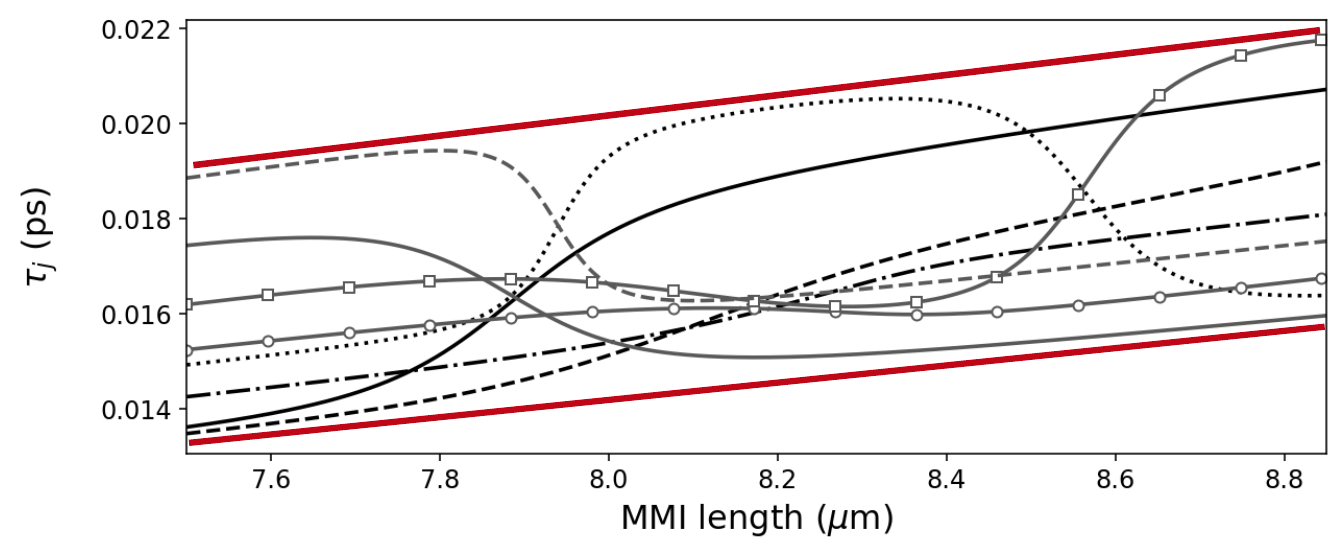}

    \caption{Calculated photon dwell time $\tau_j$ of the eight MMI cavity 
    eigenmodes $\Psi_j$ as functions of the MMI length. Thick red lines limit characteristic noise range. The calculations 
    are performed for $W=3.5\,\mu\mathrm{m}$, $a=0.8\,\mu\mathrm{m}$, 
    $\theta=0.1\,\mathrm{rad}$, and $\lambda=1.55\,\mu\mathrm{m}$.}
    \label{fig:clip_length}
\end{figure}

Similar to optical resonator we derive output delay of $j$ mode

\begin{equation}
    \tau_{j}
    = -\frac{1}{\ln|\mu_j|^2}
    \frac{\partial \arg\mu_j}{\partial\omega}.
    \label{eq:photon_lifetime}
\end{equation}
see Figure \ref{fig:clip_length}. The round-trip time in the MMI sets the characteristic delay between the directly transmitted signal and the echo.

The key difference from conventional cavity MMM is that, in addition to calculating round-trip losses, we must project each cavity eigenmode onto the guided mode of output ports not just one mode coupled via mirror wall. Excitation and collection coefficients of the \(j\)th resonant eigenmode are determined by the corresponding overlap integrals at the input and output facets of the MMI, respectively.

\begin{equation}
\begin{aligned}
    \gamma_j
    &= \int_S \psi_{\mathrm{out}}^*(x)
    \Psi_j(x,z_0)\,dx,
    \\[6pt]
    \alpha_j
    &= \int_S \widetilde{\Psi}_j^*(x,0)
    \psi_{\mathrm{in}}(x)\,dx.
\end{aligned}
\label{eq:alpha-gamma}
\end{equation}

Here, $\widetilde{\Psi}_j$ denotes the left eigenmode of the
non-Hermitian round-trip operator $M$, obtained by solving
the adjoint eigenvalue problem
\begin{equation}
    M^\dagger \widetilde{\Psi}_j(x,z)
    = \mu_j^* \widetilde{\Psi}_j(x,z).
\end{equation}
Since propagation within the uniform MMI region is unitary,
the biorthogonality of the left and right eigenmodes is
preserved at any longitudinal position $z$. After $N$ round trips, each right eigenmode acquires
a complex amplitude factor $\mu_j^N$. Accordingly, the
forward echo field at an arbitrary longitudinal position
$z$ is given by
\begin{equation}
\Psi_{\mathrm{echo}}^{(N)}(x,z)
=
\sum_j \alpha_j\mu_j^N\Psi_j(x,z),
\label{eq:forward_echo_N}
\end{equation}

The total forward echo field is obtained by summing the contributions:
\begin{equation}
\begin{aligned}
\Psi_{\mathrm{echo}}(x,z)
&=
\sum_{N=1}^{\infty}
\Psi_{\mathrm{echo}}^{(N)}(x,z)\\[4pt]
&=
\sum_j \alpha_j
\frac{\mu_j}{1-\mu_j}
\Psi_j(x,z).
\end{aligned}
\label{eq:total_forward_echo}
\end{equation}

The forward echo power coupled into the fundamental
mode of the selected output waveguide is given by
\begin{equation}
P_{\mathrm{echo}}
=
\left|
\int_S
\psi_{\mathrm{out}}^*(x)
\Psi_{\mathrm{echo}}(x,z_0)\,dx
\right|^2.
\end{equation}

substituting \eqref{eq:total_forward_echo} we got

\begin{equation}
P_{\mathrm{echo}}
=
\left|
\sum_j \alpha_j \gamma_j
\frac{\mu_j}{1-\mu_j}
\right|^2.
\label{eq:total_echo_power}
\end{equation}

There are few strategies for design: reflections minimization, transform reflection to orthogonal mode of specific output, or remove echo from target time-bin. Alternatively, the timing of forward echoes can be controlled by varying the number and configuration of MMIs in the circuit. For example, a cascade of \(1\times2\) MMIs can be replaced by a single \(1\times8\) MMI, allowing the echo arrival times to be shifted outside the detection window. As shown in Fig.~\ref{fig:clip_length}, the modal lifetimes \(\tau_j\) exhibit distinct upper and lower bounds, which serve as key parameters for optimizing the MMI design to minimize echo persistence. Although the echo comprises a band of resonant modes, only a subset of these modes couples efficiently to the target output port. This modal selectivity provides an additional degree of freedom for fine-tuning the MMI geometry. Further bellow we develop a design strategy that exploits this property to further suppress the forward and backward echo.

\section{Mode Mixing at Longitudinal Linear Tilt}

For uniform reflection coefficient $r_0$, Eq.~\eqref{eq:Rmn_general} becomes

\begin{equation}
R_{mn}
= r_0
\underbrace{
\int_{S}
\psi_m^*(x)
\exp\!\left[-i q_{mn} f(x)\right]
\psi_n(x)\,dx
}_{\displaystyle R_{mn}^{\mathrm{geom}}},
\label{eq:R}
\end{equation}

The round-trip operator becomes
\begin{equation}
M = LPRP
= r_0^2
\underbrace{
L^{\mathrm{geom}} P R^{\mathrm{geom}} P
}_{M^{\mathrm{geom}}}.
\end{equation}
Consequently, its eigenvalues satisfy
\begin{equation}
\mu_j = r_0^2 \mu_j^{\mathrm{geom}}.
\end{equation}

Photon dwelling time becomes
\begin{equation}
\tau_j
=
\frac{\partial_\omega \arg\mu_j}
{\underbrace{-4\ln|r_0|}_{\text{Facet losses}}
\;\underbrace{-\ln|\mu_j^{\mathrm{geom}}|^2}
_{\text{Geometrical losses}}},
\end{equation}

Factor of facet loss strongly dominates and it is enough for most classic applications but for single photons PIC with strong pump even small remaining echo can blind single photon detectors. Despite small dwelling time in one MMI, in case of cascaded MMIs where delay can be accumulated but echo order of one is strongly dominates which makes first order analytical solution correct, see Section \ref{sec:checker} and \ref{sec:fdtd}.

For the mirror-symmetric linear facets, the reflector profile can be written as

\[
f(x)
=
s\left(|x|-x_c\right),
\qquad
x_c=\frac{a+b}{2},
\qquad
s=\tan\theta
=
\frac{z}{b-a}.
\]

and therefore

\[
f(-x)=f(x).
\]

The MMI modes satisfy

\[
\psi_n(-x)
=
p_n\psi_n(x),
\qquad
p_n=\pm1.
\]

we obtain

\begin{equation}
R_{mn}
=
r_0
\left(1+p_mp_n\right)
\int_a^b
\psi_m^*(x)
\exp\!\left[-iq_{mn}f(x)\right]
\psi_n(x)\,dx .
\label{eq:parity}
\end{equation}

Therefore, for modes of opposite parity,

\[
R_{mn}=0,
\qquad
p_m\neq p_n.
\]

For modes of equal parity,

\[
R_{mn}
=
2r_0
\int_a^b
\psi_m^*(x)
\exp\!\left[-iq_{mn}f(x)\right]
\psi_n(x)\,dx ,
\qquad
p_m=p_n.
\]

Splitting the integral over the two reflector, using the modal parity relations, and trigonometry the exact matrix element become:

\begin{equation}
\begin{aligned}
R_{mn}
&= \frac{r_0\ell}{W}\,e^{-i q_{mn} z_0}
\\[3pt]
&\quad {}\times \Bigl\{
   e^{i\Delta_{mn}(x_c+W/2)}
   \operatorname{sinc}\!\bigl[\tfrac{\ell}{2}(\Delta_{mn}-K_{mn})\bigr]
   + e^{-i\Delta_{mn}(x_c+W/2)}
   \operatorname{sinc}\!\bigl[\tfrac{\ell}{2}(\Delta_{mn}+K_{mn})\bigr]
\\[3pt]
&\qquad {}-
   e^{i\sigma_{mn}(x_c+W/2)}
   \operatorname{sinc}\!\bigl[\tfrac{\ell}{2}(\sigma_{mn}-K_{mn})\bigr]
   - e^{-i\sigma_{mn}(x_c+W/2)}
   \operatorname{sinc}\!\bigl[\tfrac{\ell}{2}(\sigma_{mn}+K_{mn})\bigr]
   \Bigr\}.
\end{aligned}
\end{equation}

where

\[
\Delta_{mn}=k_m-k_n,
\qquad
\sigma_{mn}=k_m+k_n,
\]

\[
K_{mn}=q_{mn}s
=
(\beta_m+\beta_n)\tan\theta,
\]

\[
q_{mn}=\beta_m+\beta_n,
\qquad
\ell=b-a,
\qquad
\operatorname{sinc}(x)
=
\frac{\sin x}{x}.
\]

\[
\frac{\ell}{W}
\operatorname{sinc}\!\left[\frac{(\Delta_{mn}-K_{mn})\ell}{2}\right]
=
\frac{2\sin\!\left[(\Delta_{mn}-K_{mn})\ell/2\right]}
     {\pi(m-n)-W K_{mn}},
\]

\begin{equation}
R_{mn}
=
\mathcal{O}\!\left(
\frac{1}{|m-n|}
\right)
\label{eq:R}
\end{equation}

The resulting expression is a linear combination of sinc functions (optical phase integral). For linear facet profile all reflection-matrix elements $R_{mn}$ can be evaluated analytically. The subsequent derivations, however remain valid for any mirror-symmetric profile, provided that the angular dependence of the Fresnel reflection coefficient is to be a constant. Angular dispersion correction due to tilted waveguide interface is given in Section \ref{sec:ang}.

\section{Inverse design}
\label{sec:inv}

\begin{figure}[!htbp]
    \centering
    \includegraphics[width=\linewidth]{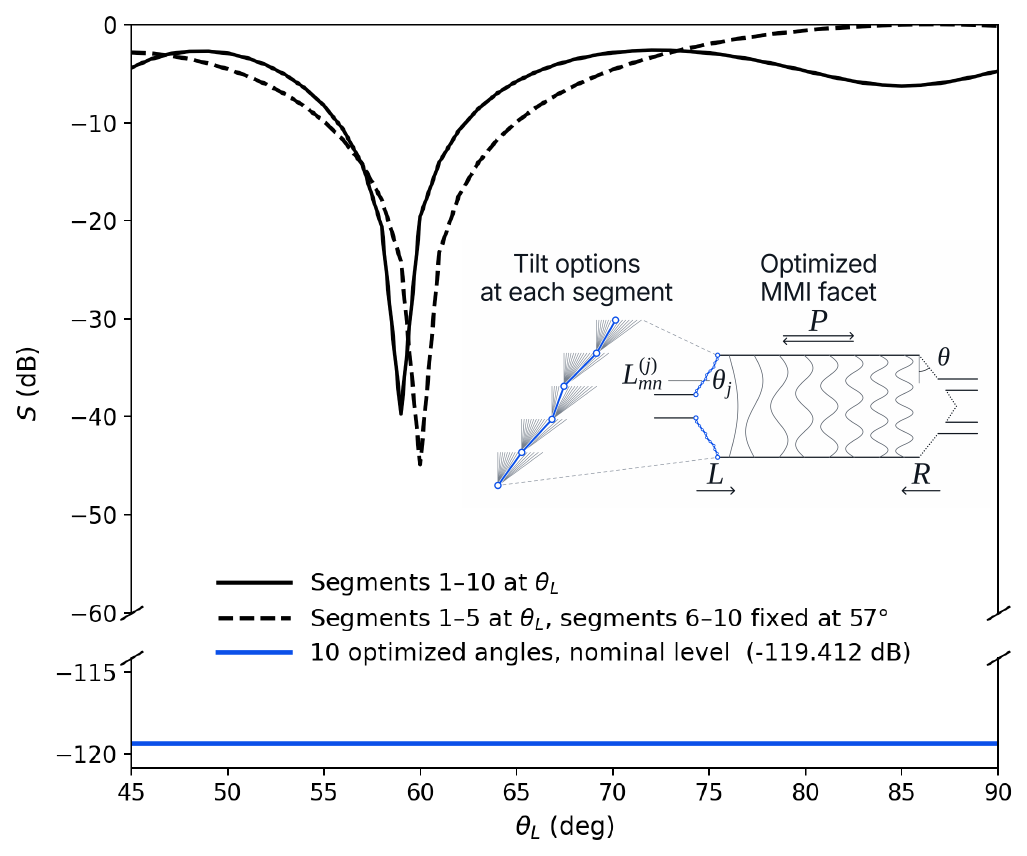}
    \caption{Calculated first order forward echo suppression as a function of the left reflecting boundary angle \(\theta_L\). The black solid curve corresponds to a uniform tilt of all ten segments, while the black dashed curve represents the variation of segments 1–5 with segments 6–10 fixed at \(57^\circ\). The blue horizontal line indicates the nominal echo level obtained by independently optimizing all ten segment angles. All curves are normalized to the common maximum of the two angular sweeps. Insert demonstrate left wall iteration procedure.}
    \label{fig:id_a}
\end{figure}

To describe an arbitrary mirror-symmetric reflecting wall, we approximate its profile by $J$ piecewise-linear segments.
Each segment is characterized by its interval
$\ell_j$, inclination angle $\theta_j$, and local
reflection coefficient $r_j$. The corresponding reflection
matrix elements are obtained by coherently summing the
contributions of all segments, see Figure \ref{fig:mmi} and insert on Figure \ref{fig:id_a},
\begin{equation}
L_{mn}
=
2\sum_{j=1}^{J} r(\theta_j)
\int_{\ell_j}
\psi_m^*(x)
e^{-i q_{mn} f_j(x)}
\psi_n(x)\,dx,
\qquad p_m=p_n,
\label{eq:sum}
\end{equation}

\begin{figure}[!htbp]
    \centering
    \includegraphics[width=\linewidth]{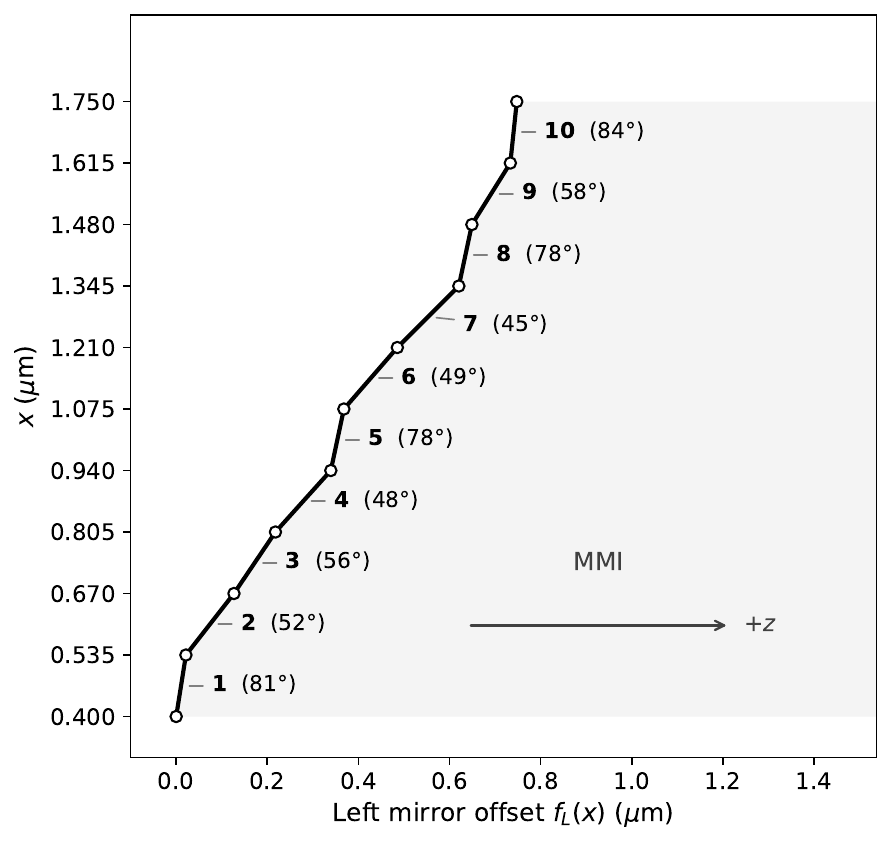}
    \caption{Optimized profile of the left reflecting boundary of the MMI obtained through inverse design.}
    \label{fig:id_m}
\end{figure}

Using results of Section \ref{sec:twom} for right wall of $1\times 2$ MMI which we fix it at $a=1$ and $\theta = 11.5^{\circ}$ we optimize segmented left wall for forward echo. We choose the tilt angle of the left facet to exceed the maximum propagation angle of all guided MMI modes relative to the longitudinal axis. Under this assumption, the MMI eigenmode spectrum remains unperturbed, and the initial modal excitation is determined solely by the field at the exit of the input waveguide, independently of the left reflector.

We fix the MMI width and reflected-wall discretization by splitting each symmetric wall to 10 segments, then run a 2D loop over all wall sections for each tilt angle once. Using these calculated values, we construct reflection and round-trip matrices to evaluate the reflection echo in the target channel. Any optimization algorithms can be used to speed up convergence at this stage. Crucially, we replace full electromagnetic simulations with memory lookups and matrix multiplications, yielding a major performance boost without needing an electromagnetic solver or GPU—and making the method easy to implement on any MPI-capable architecture. Compared with GPU-accelerated 3D FDTD, this approach achieves roughly a $10^6\times$ speedup per evaluation. At the same time, values derived during previous iterations are reusable despite to FDTD. We verify analytical solution via 3D FDTD in Section \ref{sec:fdtd}.

The fundamental modes of the input and output waveguides
are approximated by cosine,
\begin{equation}
\begin{aligned}
    \psi_{\mathrm{in}}(x)
    &=\sqrt{\frac{2}{w}}
    \cos\left(\frac{\pi x}{w}\right),\\[6pt]
    \psi_{\mathrm{out}}(x)
    &=\sqrt{\frac{2}{w}}
    \cos\left[\frac{\pi}{w}
    \left(x-\frac{W}{4}\right)\right],
\end{aligned}
\end{equation}
where $w=0.8\,\mu\mathrm{m}$ is the common width of the
input and output waveguides. Owing to the mirror symmetry
of the structure, we consider only the upper output port
located at $x=W/4$. 

In the following sweep, we restrict
our consideration to the first-order forward echo
($N=1$), for which the transfer matrix $F=P(RPRP)=PM$ yields the same expression as \eqref{eq:alpha-gamma} because of the definition of $\gamma$ we choose

\begin{equation}
    P_{\mathrm{echo}}^{(1)}
    =\left|\sum_j\alpha_j\gamma_j\mu_j\right|^2.
\end{equation}

As shown in Fig.~\ref{fig:id_a} and summarized in Table~\ref{table1},
a uniform left mirror tilt of $\theta_L=59^\circ$ provides an echo suppression
of $34.98\,\mathrm{dB}$ relative to the flat input facet. Dividing the
reflecting boundary into two groups of segments with independently
adjustable angles increases the suppression to $40.17\,\mathrm{dB}$.
A substantially greater improvement is achieved by independently
optimizing all ten segment angles. The resulting boundary profile,
shown in Fig.~\ref{fig:id_m}, yields a nominal echo suppression
of $114.67\,\mathrm{dB}$ relative to the flat facet.

The proposed approach is advantageous over smooth wall-deformation designs because it naturally enforces foundry design rule check (DRC), which we consider in our simulations. Critical dimensions directly specifying the angle between intersecting straight line segments. We consider MMI without input/output waveguide tapers for transparency of formalism. Tapers can be accounted the same manner via in/out mode and adding reflection surfaces to the sum \eqref{eq:sum}.

\begin{table}[ht]
\centering
\caption{Calculated first order forward echo levels for different input facet
profiles. Segment angles are listed from the center toward the
outer edge of the MMI.}
\label{tab:echo_optimization}
\footnotesize
\setlength{\tabcolsep}{2pt}
\begin{tabular*}{\linewidth}{@{\extracolsep{\fill}}l*{10}{c}r@{}}
\hline
Profile & \multicolumn{10}{c}{Segment angles ($^\circ$)} & $S$ (dB) \\
\hline
Uniform tilt & 59 & 59 & 59 & 59 & 59 & 59 & 59 & 59 & 59 & 59 & $-39.720$  \\
Two groups   & 60 & 60 & 60 & 60 & 60 & 57 & 57 & 57 & 57 & 57 & $-44.911$  \\
Optimized    & 81 & 52 & 56 & 48 & 78 & 49 & 45 & 78 & 58 & 84 & $-119.412$ \\
\hline
\end{tabular*}
\label{table1}
\end{table}

\section{Analytical solution: first order back-reflection }
\label{sec:checker}

\begin{figure}[t]

    \includegraphics[width=0.90\columnwidth]{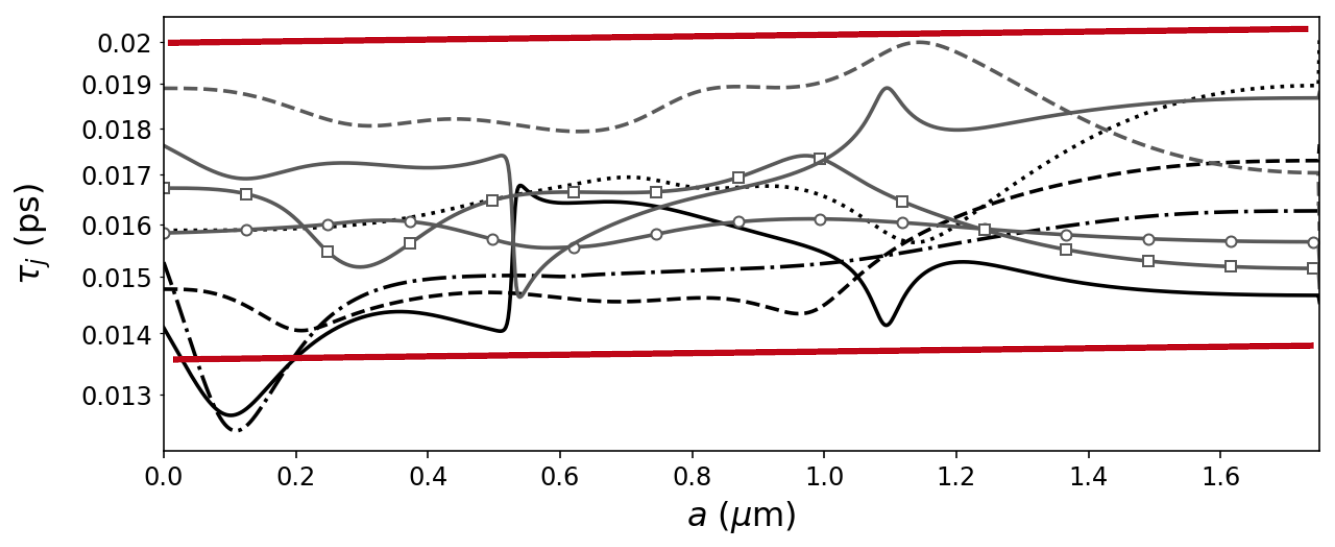}

    \caption{Calculated 
    effective photon dwell $\tau_j$ as a function of $a$. Thick red lines limit characteristic noise range.}
    \label{fig:clip_a}
\end{figure}

As shown in Fig.~\ref{fig:clip_a}, the echo dwell time depends only weakly on the width of the tilted regions. An alternative optimization strategy is to minimize the coupling of the echo into a selected output port. We develop an analytical model for the first-order echo, which is typically the strongest. 

In the conventional mode ordering, the mode parities alternate as

\[
(\mathrm{e},\mathrm{o},\mathrm{e},\mathrm{o},
\mathrm{e},\mathrm{o},\ldots).
\]

The reflection matrix then has the approximate checkerboard-banded form

\[
R=
\begin{pmatrix}
R_{11}          & 0               & R_{13}          & 0               & \epsilon_{15} & 0               & \cdots \\
0               & R_{22}          & 0               & R_{24}          & 0             & \epsilon_{26} & \cdots \\
R_{31}          & 0               & R_{33}          & 0               & R_{35}        & 0               & \cdots \\
0               & R_{42}          & 0               & R_{44}          & 0             & R_{46}          & \cdots \\
\epsilon_{51}   & 0               & R_{53}          & 0               & R_{55}        & 0               & \cdots \\
0               & \epsilon_{62}   & 0               & R_{64}          & 0             & R_{66}          & \cdots \\
\vdots          & \vdots          & \vdots          & \vdots          & \vdots        & \vdots          & \ddots
\end{pmatrix}.
\]

using \eqref{eq:R} and the fact that higher order modes are lossy, it can be considered that coupling between the nearest modes of the same parity dominates over the higher-order same-parity coupling,

\[
\left|R_{n,n+2}\right|
\gg
\left|\epsilon_{n,n+4}\right|.
\]

After reordering the basis so that all even modes precede all odd modes,

\[
(e_1,e_2,e_3,\ldots,o_1,o_2,o_3,\ldots),
\]

the reflection matrix takes the block-diagonal form

\[
R=
\begin{pmatrix}
R_{\mathrm e}^{\mathrm{band}} & 0 \\
0 & R_{\mathrm o}^{\mathrm{band}}
\end{pmatrix}
=
R_{\mathrm e}^{\mathrm{band}}
\oplus
R_{\mathrm o}^{\mathrm{band}}.
\]

For example, the even-parity block is approximately three diagonal:

\[
R_{\mathrm e}^{\mathrm{band}}
=
\begin{pmatrix}
R_{e_1,e_1} & R_{e_1,e_2} & 0             & \cdots \\
R_{e_2,e_1} & R_{e_2,e_2} & R_{e_2,e_3}   & \cdots \\
0           & R_{e_3,e_2} & R_{e_3,e_3}   & \cdots \\
\vdots      & \vdots      & \vdots        & \ddots
\end{pmatrix}.
\]

The odd-parity block \(R_{\mathrm o}^{\mathrm{band}}\) has the same
tridiagonal structure.

The back-reflected matrix can be written as

\[
B=PRP.
\]

Since both the reflection and propagation matrices separate into even- and
odd-parity subspaces,

\[
R=R_{\mathrm e}\oplus R_{\mathrm o},
\qquad
P=P_{\mathrm e}\oplus P_{\mathrm o},
\]

the round-trip matrix has the same block structure,

\[
B=B_{\mathrm e}\oplus B_{\mathrm o}.
\]

Consequently, the even- and odd-parity round-trip eigenmodes can be treated
independently. This result provides an important simplification by reducing the multimode mixing problem to a collection of two-dimensional mode subspaces. The matrix dimension is naturally truncated by the coupler width, which determines the number of supported modes.

\subsection{Two-Mode Approximation}
\label{sec:twom}
For theoretical study we use a two-mode approximation. It is equivalent assumption that low-order modal coupling dominates over a finite range of reflector positions. Alternatively, the MMI width can be reduced to suppress higher-order modes and isolate the desired four-modes. Further we show in Section \ref{sec:fdtd} that two mode approximation leads to approx the same results as rigorous numerical treatment of full $R$. Consider a pair of nearest modes with the same parity, \((n,n+2)\). The
corresponding two-mode round-trip block matrix is

\[
B^{(n)}
=
\begin{pmatrix}
T_n & G_n \\
G_n & T_{n+2}
\end{pmatrix},
\]

where

\[
T_n
=
R_{n,n}e^{2i\beta_nL},
\]

and

\[
G_n
=
R_{n,n+2}
e^{i(\beta_n+\beta_{n+2})L}.
\]

The two round-trip eigenvalues are

\[
\mu_{n,\pm}
=
\frac{T_n+T_{n+2}}{2}
\pm
\sqrt{
\left(
\frac{T_n-T_{n+2}}{2}
\right)^2
+
G_n^2
}.
\]

\begin{figure}[t]
    \includegraphics[width=0.90\columnwidth]{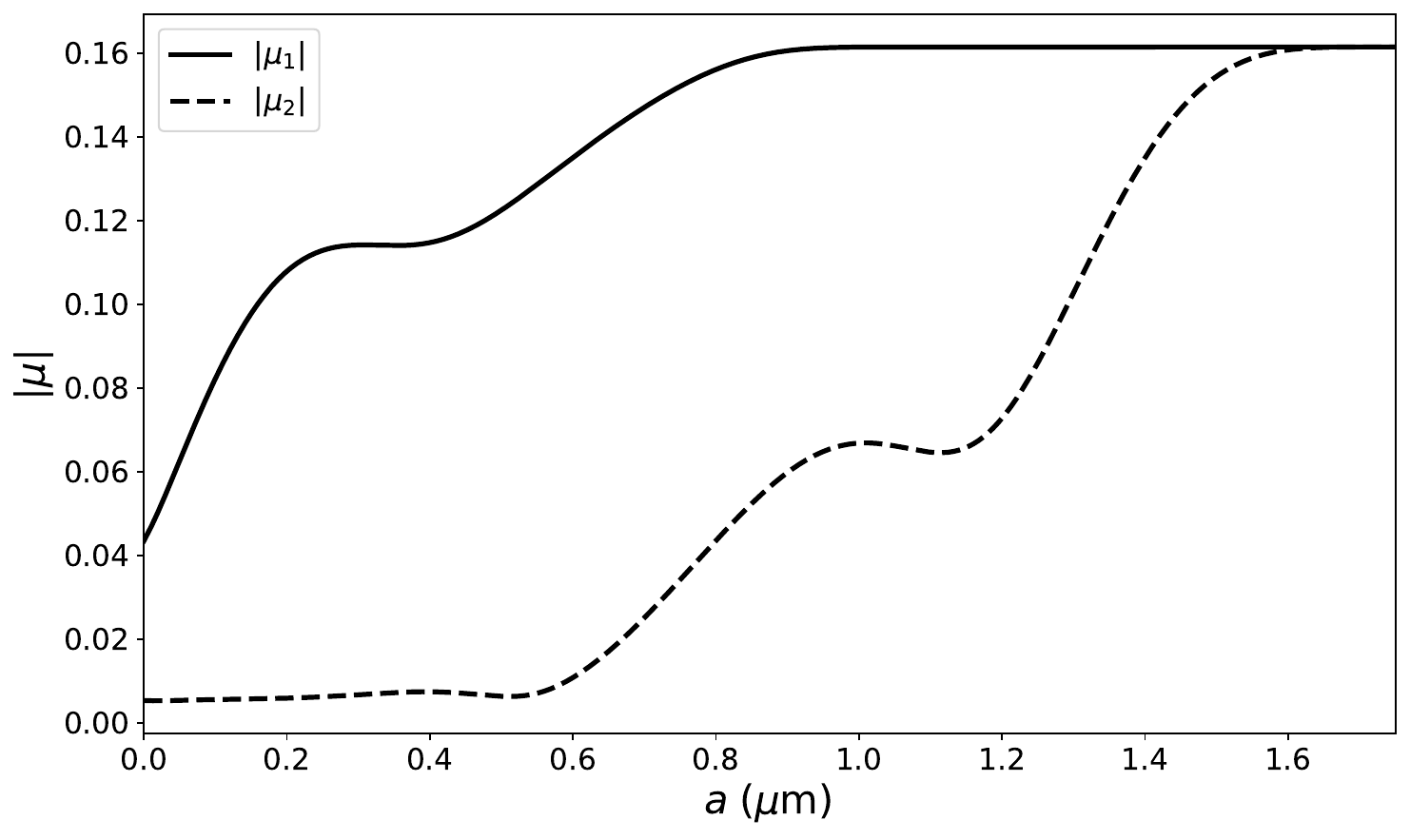}
    \caption{Magnitude of the round-trip eigenvalues $|\mu|$ as a function of the inner facet coordinate $a$. Solid and dashed curves show the $\pm$ eigenvalues of the full multimode round-trip matrix $M$  for modes couple $(1,3)$ calculated mode-mixing coefficients for SiN-SiO$_2$ interface with W=3.5 $\mu\mathrm{m}$ and s=0.2.}
    \label{fig:mu}
\end{figure}

This result is similar of coupled-mode theory (CMT) formalism. Eigenvalues are presented on Figure  \ref{fig:mu}. 

\[
\mathbf{v}_{n,\pm}
=
\begin{pmatrix}
v_{n,\pm}\\
v_{n,\pm}
\end{pmatrix}
=
\begin{pmatrix}
G_n\\
\mu_{n,\pm}-T_n
\end{pmatrix},
\]

We omit normalization constant considering it should be included. Following to CMT the eigenvectors may be parameterized by the hybridization angle $\eta_n$ is determined by

\[
\tan(2\eta_n)
=
\frac{2G_n}{T_n-T_{n+2}}.
\]

\[
\mathbf v_{n,+}
=
\begin{pmatrix}
\cos\eta_n\\
\sin\eta_n
\end{pmatrix},
\qquad
\mathbf v_{n,-}
=
\begin{pmatrix}
-\sin\eta_n\\
\cos\eta_n
\end{pmatrix}.
\]

\begin{figure}[ht]
    \centering
        \includegraphics[width=\linewidth]{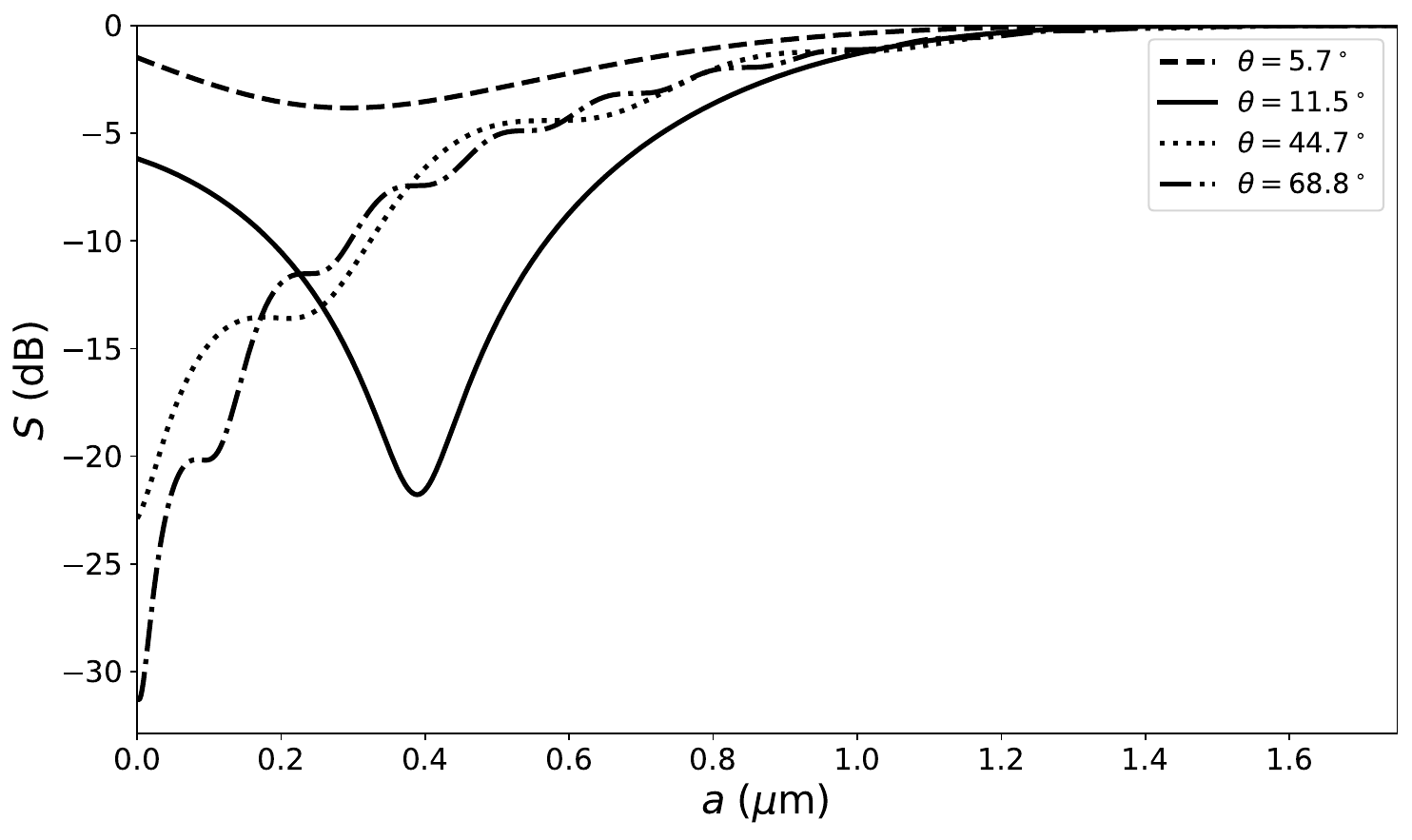}
        \caption{Echo suppression $S$ as a function of the slope size $a$
        for different reflector slopes, round trip order of $N=1$.}
        \label{fig:Pecho_a}
\end{figure}


\begin{figure}[ht]
    \centering
    \includegraphics[width=\linewidth]{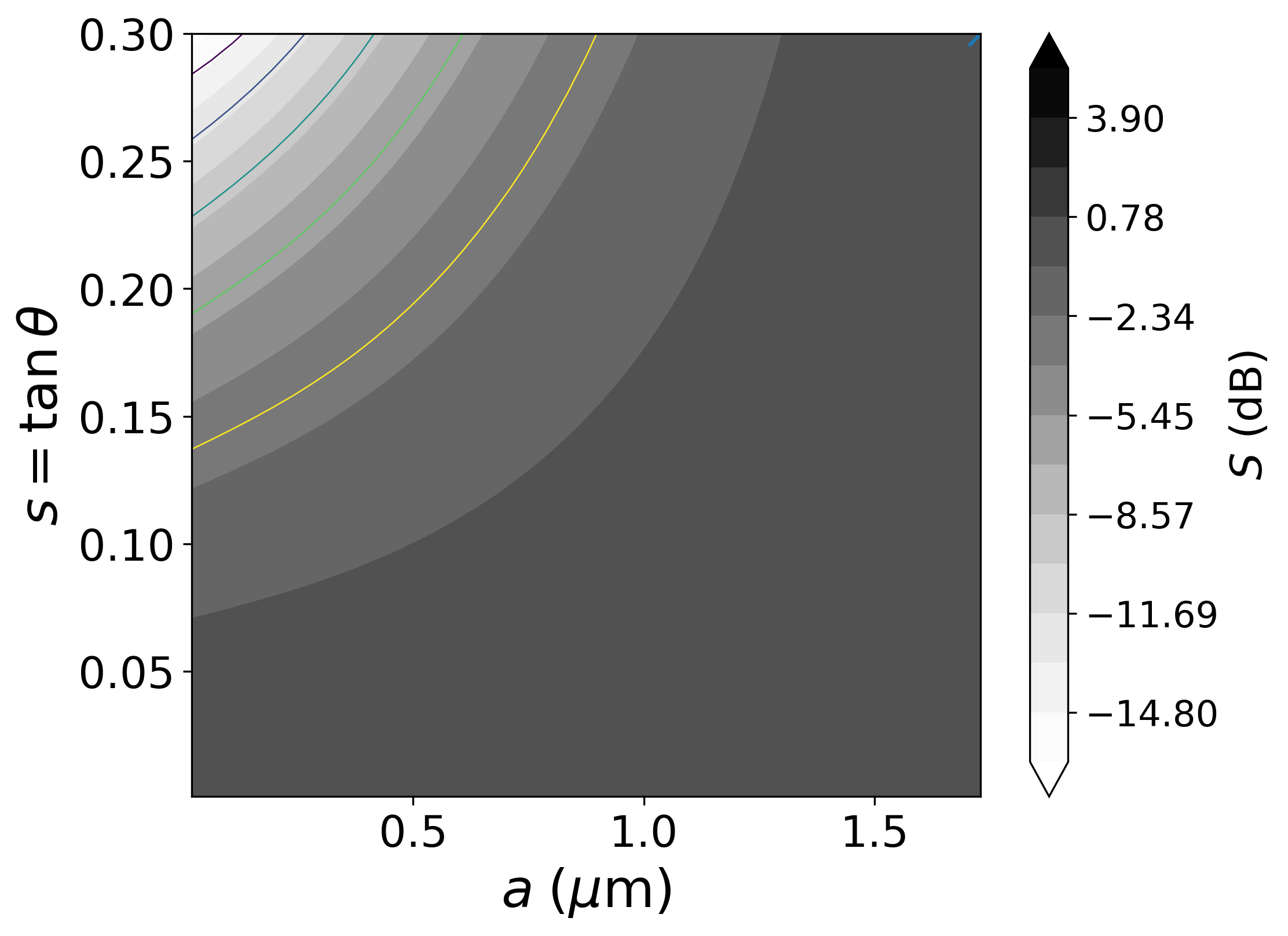}
    \caption{Echo suppression $S$ as a function of the slope size $a$
    and reflector slope $s$, in dB relative to the zero-slope case. The colored contour lines are spaced at 3 dB intervals.}
    \label{fig:Pecho_c}
\end{figure}

Thus, the mixing angle $\eta_n$ determines how the physical input is
distributed between the two round-trip eigenchannels. By engineering $\eta_n$ together with the magnitudes and
phases of $\mu_{\pm}$, destructive interference can be obtained in a
selected output channel at a prescribed round-trip order.

A relevant question is whether suppressing the return to the input mode after a single round trip merely transfers the reflected field to other undesirable modes, which may become populated after several round trips. This is indeed possible, however the MMI behaves as a very-low-$Q$ effective resonator because the interface reflectivity is weak and the round-trip amplitudes decay rapidly. Consequently, higher-order returns are strongly attenuated. The echo power is

\begin{equation}
P_{\mathrm{echo}}
=
\left|
\cos^2\eta_n\,
\mu_{n,+}
+
\sin^2\eta_n\,
\mu_{n,-}
\right|^2.
\label{Pecho}
\end{equation}

This is a particularly useful expression because it describes the phenomenon entirely in terms of the eigenproblem of the round-trip matrix. The round-trip eigenvalue $\mu_n$ (see Figure \ref{fig:mu}) characterizes the cavity-like behavior of eigenchannel $n$: its magnitude determines the amplitude retained after each round trip, while its phase gives the accumulated round-trip phase. Hybridization parameter $\eta_n$ couples modes with different decay rates and redirects the reflected energy into modal superpositions that have weak overlap with the access waveguides. These mechanisms act together to suppress the echo by transferring energy into a low-$Q$.

Figures \ref{fig:Pecho_a}, \ref{fig:Pecho_c} demonstrate calculated coherent echo power suppression $S = \frac{P_{\rm echo}(a,s)}{P_{\rm echo}(a=W/2, s=0)}$ with respect to non-modified device as a function of the slope size $a$ and angle $s$, $\lambda = 1.55 \mu m$. For $1\times2$ MMI of width W=3.5$\mu m$, $\mathrm{Si_3N_4}$--$\mathrm{SiO_2}$ material stack.

Figure \ref{fig:Pecho_a} demonstrates the possibility of suppressing the coherent echo two orders of magnitude from $2.5\%$ to nearly zero by factor of 20 dB. The minimum corresponds to destructive interference between the direct and mode-mixed return fields. Figure \ref{fig:Pecho_c} shows a two-dimensional map of echo suppression as a function of the facet tilt angle and the lateral extent of the tilted region.

We can define theoretical minimum by writing phase gap

\[
\Delta\phi_n
=
\arg\!\left(
\frac{\mu_{n,+}}{\mu_{n,-}}
\right).
\]

Its minimum with respect to the relative phase is

\[
P_{\mathrm{min}}
=
\left(
|\cos\eta_n|^2|\mu_{n,+}|
-
|\sin\eta_n|^2 |\mu_{n,-}|
\right)^2,
\]

provided that

\[
\Delta\phi_n
+
\arg\!\left(
\cos^2\eta_n\sin^{*2}\eta_n
\right)
=
(2k+1)\pi.
\]

\subsection{3D FDTD verification}
\label{sec:fdtd}

\begin{figure}
    \centering
    \includegraphics[width=\linewidth]{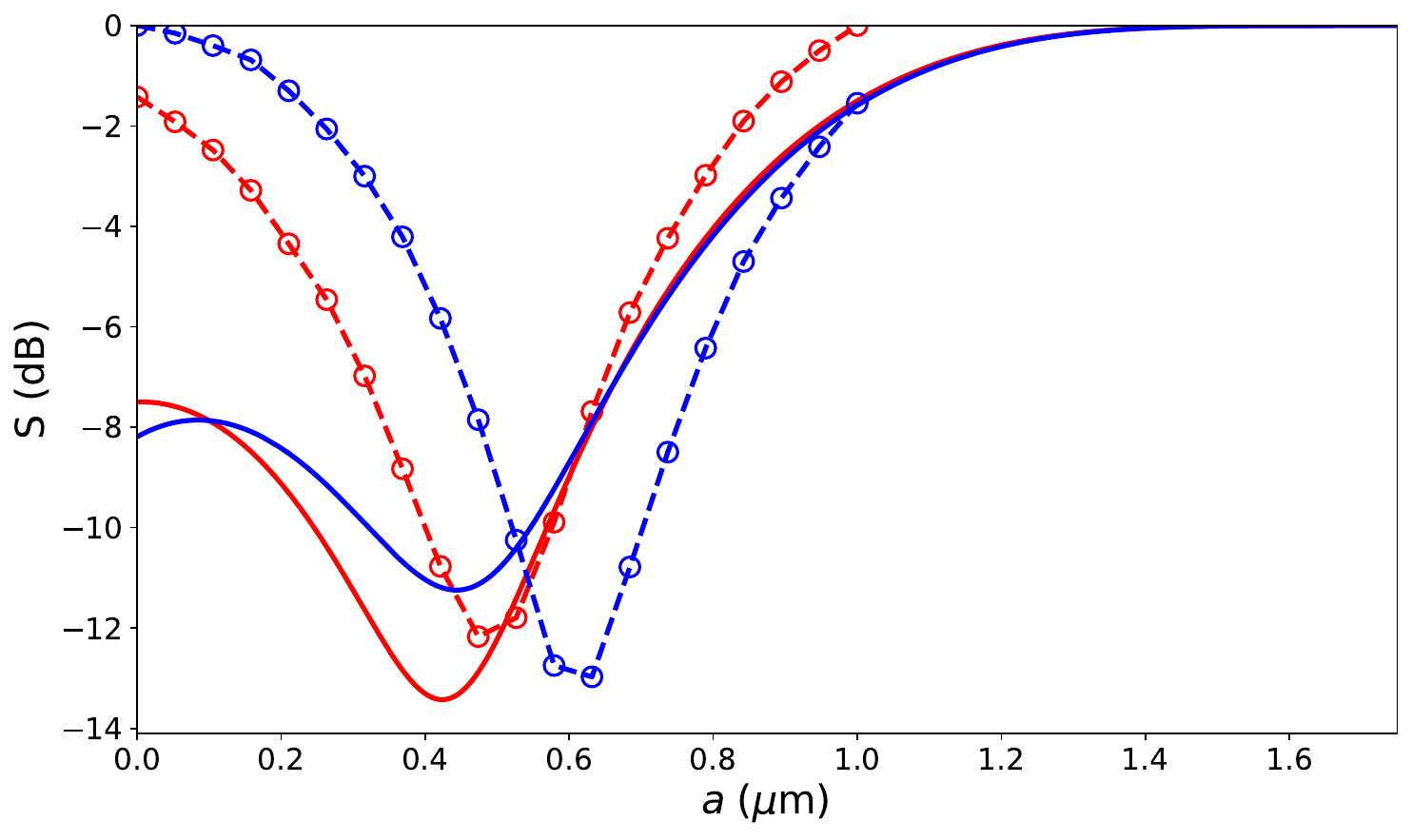}
    \caption{Echo suppression $S$ as a function of the slope size $a$. Theory and FDTD verification are presented by solid and dashed lines respectively.}
    \label{fig:fdtd}
\end{figure}

We consider the single-reflection case, \(N=1\). The FDTD simulations were performed in three dimensions, whereas the analytical model is two-dimensional. 3D FDTD simulations account for coupling to radiation losses, waveguide angular dispersion, and the full modal reflection response. The comparison in Fig. \ref{fig:fdtd} shows that the two-dimensional mode-mixing model captures the qualitative behavior and provides a useful quantitative starting point for further optimization. To align theory and FDTD we adjust theoretical $\theta$ in below of 0.05 radian which is negligible uncertainty which can be explained factors mentioned above. Red and blue curves correspond to $\theta$ values: 12.6$^\circ$  and 13.2$^\circ$  for analytics;  17.12$^\circ$  and 20$^\circ$  for numeric. Difference between red and blue curves about 1$^\circ$  for theory and 3$^\circ$  for FDTD at the same echo suppression level. We further investigate it in fabrication robustness in Section \ref{sec:robustness}. In the present model, the port tapers are assumed to exhibit the same Fresnel reflection coefficient as the surrounding facets. This approximation neglects the additional power outcoupling through the access waveguides and is therefore expected to yield a conservative estimate of the echo power. In practical devices with well-matched ports, the actual echo power may be substantially lower.

\subsection{Forward echo in two mode approximation}
\label{sec:fecho}

For the forward echo the approach is the same just one need to change round trip matrix to $F=P(LPRP)$. However formalism stays transparent there is no guaranteed checkerboard sparsity and  block-diagonal representation. Nevertheless, the mode-mixing matrix elements can still be tabulated analytically, and the resulting matrix can be diagonalized numerically. Although solution requires numerical evaluation, it is considerably simpler to implement on any matrix calculator than a full-wave electromagnetic solver.

For identical reflection matrices \(R\) at both ends for \(N\times N\) devices, the Cayley–Hamilton identity \cite{HornJohnson2013} gives, within the two-mode approximation,
\[
F=P(RPRP)=\operatorname{tr}(RP)\,(PRP)-\det(RP)\,P.
\]
Since $B=(PRP)$, the first forward echo follows directly from the backward-return matrix and the propagation matrix \(P\), without additional diagonalization.

\section{Fabrication robustness}
\label{sec:robustness}

Typical value to estimate MMI robustness comes from representation of imaging modes by radiative Gaussian modes \cite{Besse1994}. Using the same approach we estimate acceptable tilt angle tolerances which required to obtained desired mode mixing. Length, width and refractive index tolerances are known in literature \cite{Soldano1995, Besse1994}, we omit this cases and focus on angular robustness.

For a common angular
deviation $\delta\theta$ of the two facets, the echo the resulting displacement and reflection-phase error are
\begin{equation}
\begin{aligned}
\delta f(x)
=
(|x|-x_c)\sec^2\theta_0\,\delta\theta.
\end{aligned}
\end{equation}
Angular errors therefore perturb the relative reflection
phases.

\begin{equation}
\begin{aligned}
\left.\frac{\partial R_{mn}}{\partial\theta}\right|_{\theta_0}
={}&
-i r_0q_{mn}(1+p_mp_n)\sec^2\theta_0\\
&\times
\int_a^b
(x-x_c)\psi_m^*(x)
e^{-iq_{mn}s_0(x-x_c)}
\psi_n(x)\,dx,
\end{aligned}
\label{eq:reflection_angle_derivative}
\end{equation}

At the nominal facet angle $\theta_0$, the single-round trip operator is
$M_0 = P R(\theta_0) P$. Since $\mathbf{a}$ and $P$ are independent of
$\theta$, the detected echo amplitude and power depend on the facet angle
only through $R(\theta)$.

\begin{equation}
A'_0
=
\mathbf a^\dagger P
\left.
\frac{\partial R}{\partial\theta}
\right|_{\theta_0}
P\mathbf a.
\end{equation}

\begin{equation}
\begin{aligned}
P(\theta_0+\delta\theta)
&\approx |A'_0|^2\,\delta\theta^2.
\end{aligned}
\label{eq:echo_tilt_expansion}
\end{equation}

For a required suppression of $S$~dB relative to a fixed
conventional-device echo power $P_{\mathrm{ref}}$ before optimization,
\begin{equation}
P_{\mathrm{echo}}=P_{\mathrm{ref}}10^{-S/10},
\qquad
\delta\theta_{\mathrm{tol}}
\approx
\frac{\sqrt{P_{\mathrm{ref}}}}{|A'_0|}
10^{-S/20}.
\label{eq:tilt_tolerance_suppression}
\end{equation}

Finally, the angular tolerance can be expressed in terms of
fabrication dimensions. The angular tolerance can be related to geometrical fabrication
errors through the transverse extent $\ell$ and longitudinal depth $H$ of the tilted segment,
\begin{equation}
\ell=\frac{W}{2}-a,
\qquad
H=\ell\tan\theta.
\end{equation}
At fixed $a$, their first-order variations satisfy
\begin{equation}
\delta H
\approx
\frac{\tan\theta_0}{2}\,\delta W
+
\ell\sec^2\theta_0\,\delta\theta.
\end{equation}
For a width variation at fixed $H$ and $a$,
\begin{equation}
\delta\theta
\approx
-\frac{\sin(2\theta_0)}{4\ell}\,\delta W
\simeq
-\frac{\sin(2\theta_0)}{2(W-2a)}\,\delta W.
\label{eq:dw}
\end{equation}

Resolving \eqref{eq:dw} and \eqref{eq:tilt_tolerance_suppression} give tolerated values, where fraction $\frac{|A'_{0}|}{\sqrt{P_{\mathrm{ref}}}}$ can be extracted from simulations, for example from curves presented on Fig. \ref{fig:Pecho_c} while $\delta W$ defined by fabrication process tolerances. As gap between curves become bigger reaching minimum point then following angular derivative increase and design become less robust (change the difference between curves).

For example, assuming the worst commercial PIC foundry ISO line width variance of \(\delta W=50\,\mathrm{nm}\). For $a_0\approx0.4\,\mu\mathrm{m}$,
and $s_0=0.2$, using the finite difference of the amplitude
magnitude as for the angular sensitivity at fixed $H$ and $a$. For a nominal suppression of $20\,\mathrm{dB}$ and an allowed
degradation of $3\,\mathrm{dB}$, the conservative tolerance
estimate is
$\delta W_{\mathrm{tol}}\approx 96\,\mathrm{nm}$,
well above the assumed $50\,\mathrm{nm}$ fabrication variance.

\section{Angular spectrum correction}
\label{sec:ang}

The quantization of the transverse wavevector in the MMI results in mode-dependent angles of incidence of the constituent plane waves on the reflecting facet. To account for the angular dependence of the Fresnel reflection coefficient, we introduce a second-order correction to the reflection matrix \(R\). Wave reflection for tilted waveguide rigorously solved in \cite{Einziger1988}. The correction to $R$-matrix is given by:

\begin{equation}
\begin{aligned}
R_{mn}
&= r_0 \int_S
   \phi_m^{*}(x)\,\phi_n(x)\,
   e^{-i q_{mn} f(x)}\,\mathrm{d}x
\\[4pt]
&\quad {}+ \frac{r_0}{k_0^2 n_{\mathrm{r}} n_{\mathrm{clad}}}
   \int_S
   \frac{\mathrm{d}\phi_m^{*}(x)}{\mathrm{d}x}\,
   \frac{\mathrm{d}\phi_n(x)}{\mathrm{d}x}\,
   e^{-i q_{mn} f(x)}\,\mathrm{d}x
   + \mathcal{O}(k_0^{-4}).
\end{aligned}
\label{eq:R_gradient_correction}
\end{equation}

where $n_{\mathrm{clad}}$ is the refractive index of the
waveguide cladding. The second-order correction
for a mirror-symmetric reflecting facet:
\begin{equation}
    \frac{|\delta R_{mn}|}{|r_0|}
    \leq
    \frac{mn\lambda^2}{4n_r n_{\mathrm{clad}}W^2}
    \frac{1+(-1)^{m+n}}{2}.
\end{equation}
The correction preserves the parity selection rule and
its upper bound scales as $mn(\lambda/W)^2$.
Consequently, higher-order modes are potentially more
sensitive to the angular dependence of the Fresnel
reflection coefficient.

The number of guided modes can be estimated from the
cutoff condition $\beta_m > k_0 n_{\mathrm{clad}}$ as
\begin{equation}
    M \approx \frac{2W}{\lambda}
    \sqrt{n_r^2-n_{\mathrm{clad}}^2}.
\end{equation}
For the highest-order modes, $m \approx n \approx M$,
the highest correction prefactor approaches
\begin{equation}
    \frac{M^2\lambda^2}{4n_r n_{\mathrm{clad}}W^2}
    \approx
    \frac{n_r^2-n_{\mathrm{clad}}^2}
    {n_r n_{\mathrm{clad}}}.
\end{equation}
For the SiN/SiO$_2$ platform considered here, the upper
bound on the normalized second-order correction converges
to a finite value below unity ($\approx 0.663$) as the
MMI width increases. The actual correction is smaller due to incomplete modal overlap
and destructive interference along the reflecting facet.
Its magnitude should therefore be evaluated
using the full overlap integral in \eqref{eq:R_gradient_correction}. For the MMI considered in Section \ref{sec:inv}, the second-order correction
modifies the conditions for destructive interference. The underlying physical mechanism of echo suppression
remains unchanged. The correction requires a more
accurate evaluation of the reflection mode-mixing
coefficients. Nevertheless, incorporating
the correction into the inverse design procedure yields
a new optimized geometry with a nominal echo suppression.

\section{Conclusion}

We have developed a mode-mixing formalism for multimode interferometers (MMIs) that enables the calculation of echo dwell times and the suppression of reflection-induced echoes. We derived an analytical solution for a linearly tilted reflecting boundary and demonstrated that mode mixing can be deliberately engineered to suppress echoes. Even simple analytical model predicts an echo suppression of \(20\,\mathrm{dB}\). The proposed formalism offers a computational speedup of approximately \(10^{6}\) compared with full 3D FDTD simulations, making it particularly advantageous for inverse design. Using this approach, we achieved a predicted echo suppression exceeding \(100\,\mathrm{dB}\). The fabrication-tolerance analysis quantifies the sensitivity of echo suppression to deviations from the nominal facet tilt angle. Agreement between full 3D FDTD simulations and theoretical predictions supports the validity of the proposed mode-mixing formalism.

\section{Disclosures}
The authors declare no conflicts of interest. Data access possible by request.

\appendix

\end{document}